\PassOptionsToPackage{nameinlink}{cleveref}
\documentclass[a4paper,USenglish,oldauthorstyle,cleveref,autoref,numberwithinsect]{lipics-v2021}
\usepackage{microtype,needspace}
\hideLIPIcs
\usepackage{mathtools}
\usepackage{booktabs,longtable}
\usepackage{tikz}
\definecolor{leanPink}{HTML}{D43D79}
\newcommand{\leanIcon}{%
  \tikz[baseline=-.055em,x=1em,y=1em,line width=.055em,
        draw=leanPink,line cap=round,line join=round]{%
    \draw (0,.72) -- (.31,.54) -- (.31,.18) -- (0,0)
          -- (-.31,.18) -- (-.31,.54) -- cycle;
    \draw (-.31,.54) -- (0,.36) -- (.31,.54) (0,.36) -- (0,0);}}
\numberwithin{equation}{section}
\EventShortTitle{}
\AtBeginDocument{\hypersetup{pdfauthor={Chenghua Liu and Boning Meng},pdfsubject={Exact counting for temporal and permutation CSPs}}}

\newcommand{\N}{\mathbb N}
\newcommand{\Q}{\mathbb Q}

\newcommand{\A}{\mathbb A}
\newcommand{\Sym}{\operatorname{Sym}}
\newcommand{\Aut}{\operatorname{Aut}}
\newcommand{\Pol}{\operatorname{Pol}}
\newcommand{\Sol}{\operatorname{Sol}}

\newcommand{\pr}{\operatorname{pr}}
\newcommand{\pat}{\operatorname{pat}}
\newcommand{\std}{\operatorname{std}}
\newcommand{\arity}{\operatorname{ar}}

\newcommand{\FP}{\mathsf{FP}}

\newcommand{\sharpP}{\mathsf{\#P}}
\newcommand{\CSP}{\operatorname{CSP}}
\newcommand{\sCSP}{\operatorname{\#CSP}}
\newcommand{\sPerm}{\operatorname{\#PermCSP}}
\newcommand{\leT}{\leq_{\mathrm T}^{\mathrm p}}
\newcommand{\eqT}{\equiv_{\mathrm T}^{\mathrm p}}
\newcommand{\ppcl}[1]{\langle #1\rangle_{\mathrm{pp}}}
\newcommand{\stirling}[2]{\left\{\begin{matrix}#1\\#2\end{matrix}\right\}}
\newcommand{\1}{\mathbf 1}
\newcommand{\Betw}{\mathrm{Betw}}
\newcommand{\Cycl}{\mathrm{Cycl}}
\newcommand{\Sep}{\mathrm{Sep}}
\newcommand{\EqConj}{\mathcal E}
\newcommand{\EqBool}{\mathcal B_=}
\newcommand{\Gord}{G_{<}}
\newcommand{\Gbet}{G_{\Betw}}
\newcommand{\Gcyc}{G_{\Cycl}}
\newcommand{\Gsep}{G_{\Sep}}
\newcommand{\Gsym}{G_{=}}
\DeclareMathOperator{\degp}{deg}

\title{Exact Counting Dichotomies for Temporal and Permutation CSPs}
\titlerunning{Exact Counting Dichotomies for Temporal and Permutation CSPs}
\author{Chenghua Liu}{Institute of Software, Chinese Academy of Sciences, Beijing, China}{liuch.russell@gmail.com}{}{}
\author{Boning Meng}{University of Regensburg, Regensburg, Germany}{mengboning2013@gmail.com}{}{}
\authorrunning{C. Liu and B. Meng}
\Copyright{Chenghua Liu and Boning Meng}

\begin{document}
\nolinenumbers
\maketitle

\begin{abstract}
We establish exact counting dichotomies for temporal and permutation
constraint satisfaction problems, which count weak orders and permutations
satisfying given ordering constraints, respectively. For temporal CSPs,
counting is polynomial-time computable if each relation
is empty or a conjunction of coordinate equalities, and is $\sharpP$-complete
otherwise. For permutation CSPs, counting is polynomial-time computable if
every predicate is empty or full, and is $\sharpP$-complete otherwise.
The distinction between allowing and forbidding ties is reflected in both
the tractable classes and the proof techniques. For every $k$-ary temporal
relation outside the tractable class, counting assignments on any fixed
chain of size at least $3k-2$ is $\sharpP$-complete. Interpolation transfers
this hardness to weak orders. For permutations, we use the classification
of permutation groups closed under taking patterns to reduce counting
linear extensions to counting satisfying permutations with only a constant
number of auxiliary variables.
\end{abstract}

\section{Introduction}\label{sec:intro}

A temporal CSP is a constraint satisfaction problem over $\Q$ whose
constraint relations are first-order definable in $(\Q;<)$ without parameters.
Such relations depend only on the relative orders and equalities of their
coordinates. Examples include precedence $x<y$, a tie $x=y$, and
betweenness $(x<y<z)\vee(z<y<x)$. Arbitrarily long precedence chains
require arbitrarily many distinct values, so no fixed finite domain
accommodates all instances.

Bodirsky and K\'ara~\cite{BK10} classified the complexity of deciding
whether a temporal instance has a solution. We ask how many orders of
the variables satisfy the constraints. The answer depends on whether
we allow ties. We classify both versions by the set of allowed relations.

Over finite domains, exact counting dichotomies cover unweighted
relations as well as nonnegative, signed, and complex algebraic
weights~\cite{CH96,DGJ09,Bul13,BDGJR09,CLX14,DR13,BDGJJR12,CCL16,CC17}.
Liu and Meng~\cite{LM26Block} showed that the tractability criterion
for complex-weighted counting CSPs is decidable and that Block
Orthogonality implies the other two conditions in that criterion.

\subsection{From permutations to temporal counting}\label{intro:models}

A satisfiable temporal instance with at least one variable has
infinitely many rational assignments: changing the used values by an
increasing bijection preserves all constraints. For ordering problems,
finite combinatorial descriptions of these assignments are often the
objects of interest.

We study two finite counting models for relative-order constraints.
In the \emph{strict-permutation model}, an assignment is a permutation
of the variable labels, as in permutation CSPs~\cite{KG13}.
In the \emph{weak-order model}, an assignment is an ordered partition
of the labels into nonempty blocks; labels in the same block are tied.
Permutations are precisely the weak orders with singleton blocks.

Counting strict permutations satisfying precedence constraints is
$\sharpP$-complete~\cite{BW91}, although deciding whether such
constraints are satisfiable only requires testing acyclicity.
In the weak-order model, constraints $x\le y$ give weak-order
extensions, studied through their structure,
enumeration, and generation~\cite{BGM03,DDBM07,DeLoof09}. Assignments
into a finite chain subject to the same inequalities are counted by
the order polynomial of the poset~\cite{Stanley86}. More general
temporal relations allow restrictions such as betweenness, which
cannot be expressed by specifying precedence pairs alone.

For linear extensions, rapid mixing~\cite{BD99}, perfect uniform
sampling~\cite{Huber06}, and approximate counting~\cite{BGHP18}
coexist with hardness of exact counting. Work on weak orders includes
uniform generation~\cite{MB02}, prescribed block sizes~\cite{DDBM07},
and Monte Carlo methods for monotone data~\cite{DDBM08}.
Our classification varies the allowed local relations and concerns
exact counting in both models.

Write $W_\Gamma$ for the weak-order count over a temporal language
$\Gamma$. We also consider two counts of assignments into finite
chains, denoted by $H_\Gamma$ and $Z_\Gamma$.
For an instance $I$ over $\Gamma$ with a finite labelled variable set
$V$, put $n=|V|$ and $[q]=\{1,\ldots,q\}$ for an integer $q\ge0$,
with $[0]=\varnothing$. Thus
\[
\begin{aligned}
 W_\Gamma(I)&=\text{number of satisfying weak orders on }V,\\
 H_\Gamma(I)&=\text{number of satisfying maps }V\to[n],\\
 Z_\Gamma(I,q)&=\text{number of satisfying maps }V\to[q].
\end{aligned}
\]
In $Z_\Gamma$, the chain size $q$ is part of the input, encoded in
binary. Every variable label contributes to the count, including labels
not occurring in constraints; temporal constraint scopes may repeat a
label. These conventions are fixed throughout the paper.

For example, take $V=\{x,y,z\}$ and the sole constraint $x<y$.
There are three satisfying strict permutations, but five weak orders:
\[
 z<x<y,\quad x<z<y,\quad x<y<z,\quad x=z<y,\quad x<y=z.
\]
Thus $W_\Gamma(I)=5$. On the chain $[3]$, there are three choices for
the pair of values assigned to $x,y$ and three independent choices for
$z$, so $H_\Gamma(I)=9$. The distinction is the treatment of ties and
of the numerical values realizing each order.

\subsection{Counting equivalence and two dichotomies}

Our first result shows that $W_\Gamma$, $H_\Gamma$, and $Z_\Gamma$
have the same exact computational complexity for every fixed finite
temporal language $\Gamma$. Write $F\eqT G$ when each counting function can be
computed in polynomial time with oracle access to the exact values of
the other. All completeness statements below use these polynomial-time
Turing reductions.

\begin{theorem}[Equivalence of counting models]\label{intro:equivalence}
For every fixed finite temporal constraint language $\Gamma$,
$W_\Gamma\eqT H_\Gamma\eqT Z_\Gamma$.
\end{theorem}

Our second result gives that classification and identifies a small
tractable class.

\begin{theorem}[Temporal counting dichotomy]\label{intro:temporal}
For every fixed finite temporal constraint language $\Gamma$, the
three counts $W_\Gamma$, $H_\Gamma$, and $Z_\Gamma$ are polynomial-time
computable if every relation in $\Gamma$ is empty or definable by a
conjunction of coordinate equalities. Otherwise all three are
$\sharpP$-complete.
\end{theorem}

The empty conjunction includes the universal relation. In the tractable
case, an empty relation makes the instance unsatisfiable; otherwise,
constraints only force specified variables to be equal.
Merging the forced equalities reduces the
remaining count to unrestricted assignments or weak orders of the
resulting classes; distinct classes may still receive the same value.
The hard case already occurs on bounded domains. If a $k$-ary relation
$R$ is neither empty nor a conjunction of coordinate equalities, then
counting assignments subject only to $R$ is $\sharpP$-complete on
\emph{every} fixed chain of size $q\ge 3k-2$ (\cref{lem:finite-witness}).
\Cref{intro:equivalence,intro:temporal} are restated together in
\cref{thm:temporal-main} and proved in \cref{sec:interpolation,sec:weak}.

The tractable class also has an algebraic characterization
(\cref{prop:weak-main}). It consists exactly of the languages admitting
a \emph{Mal'tsev polymorphism}: an operation $m:\Q^3\to\Q$ that
preserves every relation under coordinatewise application and satisfies
$m(x,y,y)=m(y,y,x)=x\quad(x,y\in\Q)$.
The definition and its role in the proof are developed in
\cref{pre:polymorphisms}.

Returning to the permutation model gives a second classification.
Write $S_k$ for the permutations of $[k]$. A permutation predicate
$P\subseteq S_k$ specifies the permitted relative orders of
$k$ distinct variable labels. For a fixed finite collection $\Lambda$
of such predicates, $\sPerm(\Lambda)$ counts the bijections
$V\to[n]$ satisfying every constraint.

\begin{theorem}[Strict-permutation counting dichotomy]\label{intro:permutation}
For every fixed finite permutation constraint language $\Lambda$,
$\sPerm(\Lambda)$ is polynomial-time computable if every predicate is
empty or full. Otherwise, $\sPerm(\Lambda)$ is $\sharpP$-complete.
\end{theorem}

Thus even a single predicate that accepts some relative permutations
and rejects others suffices for hardness. The hardness of counting
strict permutations satisfying precedence constraints~\cite{BW91}
therefore extends to every such predicate.
\Cref{thm:perm-main} restates this dichotomy;
\cref{sec:perm} gives the proof. The connection between permutations
and weak orders motivates the two models, while their classifications
use different structural arguments.
Binary disequality illustrates the change in the tractable class:
on distinct-variable scopes, every strict permutation satisfies it,
whereas counting weak orders satisfying disequalities is
$\sharpP$-complete by \cref{intro:temporal}.

Two extensions further relate the models. Counting assignments up to
automorphisms of $(\Q;\Gamma)$, with variable labels fixed, is Turing
equivalent to $W_\Gamma$ and has the same dichotomy
(\cref{thm:orbit-extension}, Appendix~\ref{sec:orbits}).
For injective assignments, temporal constraints may still repeat a
label, as in $R(x,x,y)$: distinct labels have distinct values, but
repeated occurrences have the same value. Translation into permutation
predicates gives Boolean combinations of equalities as the tractable
class (\cref{thm:inj-main}, Appendix~\ref{sec:comparison}).

\subsection{Proof ideas}

The temporal proof combines interpolation with a finite-domain counting
hardness criterion. The permutation proof uses a separate reduction from
counting linear extensions.

\emph{Recovering block counts without changing the language.}
Let $b_r(I)$ be the number of satisfying weak orders with exactly $r$
blocks. Choosing the used values gives
$Z_\Gamma(I,q)=\sum_{r=0}^n\binom qr b_r(I)$, while
$W_\Gamma(I)=\sum_{r=0}^n b_r(I)$.
Adding unconstrained labelled variables weights each old weak order
according to its block number. We show that these weights form an
invertible polynomial evaluation system, recovering every $b_r(I)$
from weak-order counts. Queries to $H_\Gamma$ recover the same
coefficients by evaluating the finite-chain counting polynomial.
All queries retain the original constraint language
(\cref{sec:interpolation}).

\emph{Finding a hard finite restriction.}
By a finite-domain hardness criterion~\cite[Lemma~24]{DR13}, it suffices
to find a primitive-positive definable relation in which three corners
of a coordinate rectangle occur but the fourth is missing.
For a $k$-ary temporal relation outside the tractable class, we find
such a rectangle in a coordinate projection. We choose a projection of minimum arity outside the tractable class.
If every rectangle in it were complete, the symmetries of $(\Q;<)$
would force every coordinate fiber to be a singleton, leading to a
contradiction.
Lifting the three corners back to the original relation uses at most
$3k-2$ distinct values. This gives an explicit finite chain on which
the hardness criterion applies, and interpolation transfers hardness
to weak orders. The finite-domain criterion handles the possibly
unequal numbers of witnesses for the projected tuples.

\emph{Encoding precedence with a controlled counting factor.}
For a nonempty proper permutation predicate $P$, we conjoin
$P$-constraints into positive diagrams whose satisfying permutations
are automorphism groups of finite structures. These groups form a
class closed under taking patterns. The existing classification of
Atkinson and Beals~\cite{AB01}, in Lehtonen's
formulation~\cite[Theorem 3.1]{Leh20}, gives four eventual forms.
For each form, we use a single set of $m-1=O(1)$ auxiliary variables
shared by all constraints, where $m$ depends only on $P$. These variables
place the $n$ original labels in one interval or circular arc. Each linear
extension gives exactly $c_n$ satisfying permutations, where the explicit
positive factor $c_n$ in \cref{lem:anchors} accounts for the permitted
boundary orders, starting points, and orientations. One oracle call
and division by $c_n$ therefore recover the number of linear extensions.

\subsection{Related work}\label{sec:related}

Temporal CSPs ask whether a satisfying assignment exists~\cite{BK10},
and temporal valued CSPs ask for the minimum cost~\cite{BBS25}.
Feasibility can be trivial even when counting is hard. With only
constraints $x\le y$, the all-equal assignment always works, yet
counting satisfying weak orders is $\sharpP$-complete by
\cref{intro:temporal}. Even though one weak order can have infinitely
many rational realizations, it contributes exactly once to our count.

For strict orders, precedence constraints give the classical problem of
counting linear extensions~\cite{BW91}. Previous work studies how its
complexity depends on the structure of the input poset, including
treewidth and modular decomposition~\cite{EGKO19,KKS20,DP23}.
We fix the allowed relative orders in each predicate and allow
arbitrary instances. Where optimization asks how many constraints a
permutation can satisfy~\cite{KG13,GHMRC11,AMW15,SSV24}, we count the
permutations that satisfy all of them.

\paragraph*{Organization.}
\Cref{sec:prelim,sec:results} give preliminaries, models, and statements.
\Cref{sec:interpolation,sec:weak} prove counting equivalence and the
temporal dichotomy. \Cref{sec:perm} proves the strict-permutation
dichotomy.
Appendices~\ref{sec:orbits} and~\ref{sec:comparison} give the orbit and
injective extensions.

\smallskip
\noindent\emph{Note.} We submitted the first version of this paper to STACS on October~12, 2026.

\section{Preliminaries}\label{sec:prelim}

\subsection{Notation}\label{pre:notation}

Let $\N=\{1,2,\ldots\}$, $\N_0=\N\cup\{0\}$, and let $\Q$ carry its
usual order. Write $[n]=\{1,\ldots,n\}$, with $[0]=\varnothing$,
and $\binom{[m]}k=\{J\subseteq[m]\mid |J|=k\}$.
For sets $A,D$, $D^A$ denotes the maps $A\to D$; we write
$A\twoheadrightarrow D$ for a surjection. The notation
$J\mathbin{\dot\cup}K$ denotes disjoint union.
For a tuple $\bar a$ and an index set $J$, $\bar a_J$ lists its
coordinates in increasing index order, and
$\pr_J R=\{\bar a_J\mid\bar a\in R\}$.
We use $[X^t]F$ for a coefficient of a polynomial or formal power series,
$\degp p$ for the degree of a nonzero polynomial, and $\1[E]$ for an indicator.

Integers use binary encoding unless an explicit list is specified.
The variable set is explicitly listed. We use $0!=1$, $0^0=1$ in
counting formulas, and
$\binom Xr=X(X-1)\cdots(X-r+1)/r!$ for $r\ge1$, with
$\binom X0=1$ and $\binom qr=0$ for integers $0\le q<r$.
Empty products equal $1$, and an empty conjunction is true.

\subsection{Complexity and exact linear algebra}\label{pre:complexity}

A function belongs to $\FP$ if a deterministic algorithm computes its
binary output in time polynomial in the input length.
A nonnegative integer-valued function $F$ belongs to $\sharpP$ if there
exist a polynomial $p$ and a polynomial-time predicate $T$ such that
\[
 F(x)=|\{w\in\{0,1\}^{p(|x|)} \mid T(x,w)\}|.
\]

The notation $F\leT G$ means that a deterministic polynomial-time
algorithm computes $F$ using polynomially many exact evaluations of
$G$ on polynomial-size inputs. Write $F\eqT G$ when both directions
hold.
A function is $\sharpP$-hard if every function in $\sharpP$ reduces to
it under $\leT$, and is $\sharpP$-complete if it is also in $\sharpP$.

We use the following interpolation fact, with polynomial bit complexity,
to recover counts from padding queries in \cref{sec:interpolation}
and Appendix~\ref{sec:orbits}.

\begin{lemma}\label{lem:interpolation}
Let $p_0,\ldots,p_{d-1}\in\Q[X]$, with $\degp p_i=i$ and nonzero
leading coefficients. If $x_1,\ldots,x_d\in\Q$ are pairwise distinct,
then $(p_i(x_j))_{0\le i<d,\ 1\le j\le d}$ is invertible.
Polynomial-size rational systems whose coefficients have polynomial
bit length can be solved exactly in polynomial time.
\end{lemma}
\begin{proof}
Writing $p_i(X)=\sum_{j=0}^i c_{ij}X^j$ gives a triangular basis-change
matrix with diagonal entries $c_{ii}\ne0$.
The monomial evaluation matrix has determinant
$\prod_{a<b}(x_b-x_a)\ne0$.
For the complexity assertion, clear denominators and use fraction-free
Gaussian elimination; determinant bounds give polynomial bit lengths
for all required numerators and denominators.
\end{proof}

\subsection{Relations, group actions, and order maps}\label{pre:groups}

All relations have positive arity, denoted $\arity(R)$.
A finite relational language $\Gamma$ consists of named relations on a
common domain $D$, giving the structure $(D;(R)_{R\in\Gamma})$.
Write $\Sym(D)$ for the group of permutations of $D$.
A subgroup $G\le\Sym(D)$ acts on assignments by $g\cdot f=g\circ f$;
$Gf=\{g\circ f\mid g\in G\}$ is the orbit of $f$, and
$\mathcal S/G$ is the set of orbits of a $G$-invariant assignment set.
We apply maps coordinatewise to tuples and relations:
$g(\bar a)=(g(a_1),\ldots,g(a_k))$ and
$g(R)=\{g(\bar a)\mid\bar a\in R\}$.
Isomorphisms, denoted by $\cong$, preserve every named relation in both
directions. The automorphism group of a structure $\A$ is $\Aut(\A)$;
put $\Gord=\Aut(\Q;<)$.

\begin{lemma}[Homogeneity of $(\Q;<)$~{\cite[Section~2.1]{BK10}}]\label{lem:order-maps}
Let $A,B\subseteq\Q$ be finite and let $\eta:A\to B$ be an
order-preserving bijection. Then $\eta$ extends to an element of $\Gord$.
\end{lemma}

\section{Counting models and main results}\label{sec:results}

\subsection{Temporal languages and instances}\label{pre:relations}

A relation $R\subseteq\Q^k$ is \emph{temporal} if it is definable by a
parameter-free first-order formula over $(\Q;<)$, allowing equality.
Parameter-free means that no rational constants are named.
The constraint language $\Gamma$ is a fixed finite set of temporal
relations; only the instance varies. Constants in running-time bounds
may depend on $\Gamma$.

\begin{definition}[Temporal instances]\label{def:instance}
An instance is $I=(V,\mathcal C)$, where $V$ is a finite labelled variable
set and $\mathcal C$ is a finite list of constraints of the forms
\[
 R(v_1,\ldots,v_k),\quad R\in\Gamma,\ v_i\in V;
 \qquad u=v;\qquad\bot.
\]
Repeated variables in a relation constraint are allowed. The symbol $\bot$
denotes an always-false constraint. For $f:V\to\Q$,
\[
 f\models I
 \iff
 \begin{cases}
 (f(v_1),\ldots,f(v_k))\in R&\text{for every relation constraint},\\
 f(u)=f(v)&\text{for every equality constraint},\\
 \bot\notin\mathcal C.&
 \end{cases}
\]
Write $\Sol_\Gamma(I)=\{f\in\Q^V \mid f\models I\}$.
\end{definition}

The variable set $V$ may contain variables that occur in no constraint.
The decision problem $\CSP(\Gamma)$ asks whether $\Sol_\Gamma(I)\ne\varnothing$.
For finite $D\subseteq\Q$, define
\[
 R_D=R\cap D^{\arity(R)},\qquad
 \Gamma_D=(R_D)_{R\in\Gamma},\qquad
 \Gamma_q=\Gamma_{[q]}.
\]
The finite-domain problem $\sCSP(\Gamma_D)$ counts satisfying maps
$V\to D$.

\subsection{Weak orders and order types}\label{pre:orders}

A \emph{weak order}, also called a total preorder, on $V$ is a binary
relation $\preceq$ which is reflexive, transitive, and total:
$u\preceq v$ or $v\preceq u$ for every $u,v\in V$.
The equivalence classes of
$u\sim v\iff(u\preceq v\ \wedge\ v\preceq u)$ are linearly ordered.
Equivalently, a weak order is an \emph{ordered partition}
\[
 \mathcal B=(B_1,\ldots,B_r),\qquad
 B_i\ne\varnothing,\quad B_i\cap B_j=\varnothing\ (i\ne j),\quad
 \bigcup_{i=1}^r B_i=V.
\]
The associated rank map is the surjection
$\rho_{\mathcal B}:V\twoheadrightarrow[r]$ with
$\rho_{\mathcal B}(v)=i$ for $v\in B_i$.
For a fixed listing $v_1,\ldots,v_n$ of the variable labels, its
\emph{normalized rank vector} is
$(\rho_{\mathcal B}(v_1),\ldots,\rho_{\mathcal B}(v_n))$.
Thus a vector is normalized precisely when its used values are
exactly $[r]$ for some $r\le n$.
A \emph{set partition} forgets the ordering of the blocks.
The unique partition of $\varnothing$ has zero blocks.

The map $f:V\to\Q$ induces the weak order
\[
 u\preceq_f v\iff f(u)\le f(v).
\]
A \emph{weak-order type} on $V$ consists of all maps $V\to\Q$
inducing a given weak order; the normalized rank vector of that weak
order represents the type.
For $r\in\N_0$, set
\begin{equation*}
 b_{\Gamma,r}(I)=
 \bigl|\{\rho\colon V\twoheadrightarrow[r] \mid \rho\models I\}\bigr|.
\end{equation*}
Usually $b_r(I)$ abbreviates $b_{\Gamma,r}(I)$ when the language is fixed.

\begin{lemma}\label{lem:types}
For $f,g:V\to\Q$,
\[
 \preceq_f=\preceq_g\iff(\exists\alpha\in\Gord)\ g=\alpha\circ f.
\]
For $R\subseteq\Q^k$, the following conditions are equivalent:
\[
 R\text{ is temporal}\Longleftrightarrow R\text{ is invariant under }\Gord\Longleftrightarrow R\text{ is a union of weak-order types on }[k].
\]
\end{lemma}
\begin{proof}
By homogeneity (\cref{lem:order-maps}), the increasing bijection
$f(v)\mapsto g(v)$ extends to an automorphism whenever the weak
orders coincide. Conversely, every such automorphism preserves the
weak order. Thus the tuple orbits are exactly the weak-order types.
By Bodirsky and K\'ara~\cite[Corollary~3]{BK10}, a relation is temporal
exactly when it is invariant under $\Gord$, equivalently when it is
a union of these orbits.
\end{proof}

\subsection{Temporal counting functions}\label{pre:counts}

\begin{definition}[Weak-order and finite-chain counts]\label{def:counts}
For a fixed finite temporal language $\Gamma$, an instance $I=(V,\mathcal C)$,
and $n=|V|$, define
\begin{align*}
 W_\Gamma(I)&=|\Sol_\Gamma(I)/\Gord|=\sum_{r=0}^n b_{\Gamma,r}(I),\\
 H_\Gamma(I)&=|\{f\colon V\to[n] \mid f\models I\}|,\\
 Z_\Gamma(I,q)&=|\{f\colon V\to[q] \mid f\models I\}|\qquad(q\in\N_0).
\end{align*}
In $Z_\Gamma$, $q$ is part of the input, encoded in binary.
For a fixed $q$, $Z_\Gamma(\cdot,q)=\sCSP(\Gamma_q)$.
\end{definition}

For $n=0$, the empty assignment has count
$1$ unless an always-false constraint is present. For $n>0$,
\begin{equation*}
 W_\Gamma(I)>0\iff H_\Gamma(I)>0
 \iff\Sol_\Gamma(I)\ne\varnothing.
\end{equation*}
The equivalence for $H_\Gamma$ uses the rank map of a satisfying weak
order, whose number of blocks is at most $n$.

For $t\in\N_0$, let $I^{+t}$ denote $I$ with $t$ new labelled variables
and no additional restrictions. Thus $|V(I^{+t})|=n+t$.

\subsection{Strict permutation counting}

\begin{definition}[Permutation counting]\label{def:perm}
Given a finite set $V$ of variables and a list of constraints,
$\sPerm(\Lambda)$ counts the permutations of $V$ in which the variables
of each constraint occur in one of its allowed relative orders.
The language $\Lambda$ is a fixed finite set of predicates.
Each constraint $P(v_1,\ldots,v_k)$ uses distinct variables and
a predicate $P\in\Lambda$ with $P\subseteq S_k$, where $S_k=\Sym([k])$.

Let $a_i=\pi(v_i)$ be the position of $v_i$ in the permutation.
The constraint holds precisely when the ranks in coordinate order satisfy
\[
 \std(a_1,\ldots,a_k)=
 \bigl(1+|\{j\in[k]\mid a_j<a_i\}|\bigr)_{i=1}^k\in P.
\]
\end{definition}

\subsection{Classification statements}\label{sec:classifications}

For a partition $\theta$ of $[k]$, define
\[
 E_\theta=\{\bar a\in\Q^k \mid 
           i,j\text{ in the same block of }\theta\implies a_i=a_j\}.
\]
Different blocks are \emph{not} required to have different values.
Let $\EqConj$ consist of all such $E_\theta$, at all positive arities,
and all empty relations.

\begin{theorem}[Temporal equivalence and dichotomy]\label{thm:temporal-main}
Let $\Gamma$ be a fixed finite temporal language. Then
\begin{equation*}
 W_\Gamma\eqT H_\Gamma\eqT Z_\Gamma.
\end{equation*}
All three functions belong to $\sharpP$, and
\[
 \begin{cases}
 W_\Gamma,H_\Gamma,Z_\Gamma\in\FP,&\Gamma\subseteq\EqConj;\\
 W_\Gamma,H_\Gamma,Z_\Gamma\text{ are }\sharpP\text{-complete},
 &\Gamma\nsubseteq\EqConj.
 \end{cases}
\]
\end{theorem}

\begin{theorem}[Permutation dichotomy]\label{thm:perm-main}
For every fixed finite permutation language $\Lambda$,
\[
 \begin{cases}
 \sPerm(\Lambda)\in\FP,
 &\forall P\in\Lambda,\ P\in\{\varnothing,S_{\arity(P)}\};\\
 \sPerm(\Lambda)\text{ is }\sharpP\text{-complete},
 &\exists P\in\Lambda,\ \varnothing\subsetneq P\subsetneq S_{\arity(P)}.
 \end{cases}
\]
In the first branch the answer is $0$ if an empty predicate occurs,
and is $n!$ otherwise.
\end{theorem}

The next section proves counting equivalence.
\Cref{sec:weak,sec:perm} give the temporal and permutation classifications,
respectively.

\section{Interpolation of weak-order counts}\label{sec:interpolation}

The block numbers $b_r(I)$ from \cref{pre:orders} contain the
information needed to pass between our counting conventions. We recover
them by the exact linear algebra of \cref{pre:complexity}.
For a weak order with $r$ blocks, one new variable can join any of the
$r$ blocks or form a singleton in any of the $r+1$ gaps, giving $2r+1$
extensions. Thus padding distinguishes block numbers even though it
adds no constraints. Repeating this operation produces the independent
weights needed to recover the full vector $(b_1(I),\ldots,b_n(I))$.

Fix a temporal language $\Gamma$ and an instance $I$ with $n\ge1$
variables. Abbreviate $b_r=b_r(I)$.

\begin{lemma}\label{lem:extension}
Let $E_t(r)$ count the weak orders obtained from a fixed weak order
with $r$ blocks by inserting $t$ new labelled variables one at a time,
each joining any existing block or forming a new block at any position. Then
\begin{align}
 E_0(r)&=1,\notag\\
 E_{t+1}(r)&=rE_t(r)+(r+1)E_t(r+1),\label{eq:Erec}\\
 \degp E_t&=t,\qquad [r^t]E_t(r)=2^t.
\notag\end{align}
The number $E_t(r)$ does not depend on the sizes of the old blocks.
For every temporal instance $I$ with $n\ge1$ variables,
\[
 W_\Gamma(I^{+t})=\sum_{r=1}^n E_t(r)b_{\Gamma,r}(I).
\]
\end{lemma}
\begin{proof}
The first new variable either joins one of the $r$ old blocks, or
creates one block in one of the $r+1$ gaps. Remaining variables are then
placed relative to $r$ or $r+1$ blocks, proving \eqref{eq:Erec}.
If $E_t$ has degree $t$ and leading coefficient $2^t$, the right
side of \eqref{eq:Erec} has degree $t+1$ and leading coefficient
$2^{t+1}$. The induction starts at $E_0=1$. An extended weak order restricts
to a unique weak order on the old variable labels. Its constraints
are satisfied exactly when the restricted order satisfies $I$,
which proves the last identity.
\end{proof}

\begin{proposition}\label{prop:block-recovery}
The values $b_1(I),\ldots,b_n(I)$ can be computed in polynomial time
from $n$ queries to $W_\Gamma$ on instances with at most $2n-1$ variables.
\end{proposition}
\begin{proof}
For $0\le t<n$, query
$W_\Gamma(I^{+t})=\sum_{r=1}^n E_t(r)b_r$.
By \cref{lem:extension,lem:interpolation}, the coefficient matrix is
invertible. The recurrence computes every required coefficient in
polynomial time. Each matrix entry $E_t(r)$ and each oracle answer
is at most the
number of weak orders on $2n$ variables, which is at most $(2n)^{2n}$.
Thus all entries have $O(n\log(n+1))$ bits, and exact linear algebra
has polynomial bit complexity.
\end{proof}

\begin{lemma}\label{lem:chain-polynomial}
For every $q\in\N_0$,
$Z_\Gamma(I,q)=\sum_{r=0}^n\binom qr b_r(I)$.
\end{lemma}
\begin{proof}
For a fixed satisfying $r$-block weak order, choose $r$ values from
$[q]$ and assign them increasingly to the ordered blocks. This is a
bijection between the $\binom qr$ choices and the assignments inducing
that weak order.
\end{proof}

\begin{proposition}\label{prop:finite-equivalence}
For every fixed finite temporal language,
\[
 W_\Gamma\eqT H_\Gamma\eqT Z_\Gamma,
 \qquad
 \sCSP(\Gamma_q)\leT W_\Gamma\quad\text{for each fixed }q.
\]
\end{proposition}
\begin{proof}
By \cref{prop:block-recovery,lem:chain-polynomial}, a $W_\Gamma$ oracle
computes $H_\Gamma$ and $Z_\Gamma$.
For binary $q$, evaluating $\binom qr$ requires polynomial time in
$n+\log(q+1)$, and
$\log_2(Z_\Gamma(I,q)+1)=O(1+n\log(q+1))$.

Conversely, set $p_I(X)=\sum_{r=0}^n b_r(I)\binom Xr$.
For $t=0,\ldots,n$,
$H_\Gamma(I^{+t})=(n+t)^t p_I(n+t)$.
Indeed, after assigning the old variables into $[n+t]$, each of the
$t$ unrestricted variables has $n+t$ choices.
Divide the query answer by $(n+t)^t$; the division is exact.
The $n+1$ values at $n,n+1,\ldots,2n$ determine $p_I$ and all its
binomial-basis coefficients by \cref{lem:interpolation}.
Their sum is $W_\Gamma(I)$.
Finally $H_\Gamma(I)=Z_\Gamma(I,n)$, proving all equivalences.
\end{proof}

\section{The temporal counting dichotomy}\label{sec:weak}

To prove the temporal counting dichotomy, \cref{sec:temporal-witnesses}
finds finite restrictions satisfying the hardness criterion of
\cref{pre:rectangles} whenever $\Gamma\nsubseteq\EqConj$.
\Cref{sec:temporal-dichotomy} transfers this hardness using
\cref{sec:interpolation}'s counting equivalence and gives polynomial-time
algorithms for $\Gamma\subseteq\EqConj$.

\subsection{Rectangularity and polymorphisms}\label{pre:rectangles}\label{pre:polymorphisms}

A \emph{primitive-positive} (pp) formula over $\Gamma$ has the form
$\varphi(\bar x)=\exists\bar y\,\bigwedge_{j=1}^s A_j(\bar x,\bar y)$,
where each $A_j$ is a relation atom using a relation from $\Gamma$,
an equality, or $\bot$.
Here $\bar x$ is a tuple of free variables and $\bar y$ is a tuple of
existentially quantified variables. The relation defined by $\varphi$ consists of
the assignments to $\bar x$ admitting at least one assignment to $\bar y$.
Write $\ppcl\Gamma$ for all relations with such definitions.
This collection is closed under conjunction, coordinate permutation,
and identification of variables. Coordinate projection is existential
quantification: for a $k$-ary relation $R$ and $\varnothing\ne J\subseteq[k]$,
\[
 (\pr_J R)(\bar x_J)\iff\exists\bar x_{[k]\setminus J}\,R(\bar x).
\]
Thus $R\in\ppcl\Gamma$ implies $\pr_J R\in\ppcl\Gamma$.

For a nontrivial coordinate split $[k]=J\mathbin{\dot\cup}K$, identify
$R$ with a binary relation on $D^J\times D^K$.
The split is \emph{rectangular} if
\begin{equation}\label{eq:rectangle}
(\bar u,\bar v),(\bar u,\bar v'),(\bar u',\bar v')\in R
 \quad\Longrightarrow\quad(\bar u',\bar v)\in R.
\end{equation}
A relation has the \emph{parallelogram property}~\cite{KS12} if it
is rectangular at every nontrivial coordinate split. Following Dyer
and Richerby~\cite{DR13}, we call $\Gamma$ \emph{strongly rectangular}
if every relation in $\ppcl\Gamma$ has the parallelogram property.

\begin{theorem}\label{thm:finite-obstruction}
\cite[Lemma 24]{DR13}
For every fixed finite relational language $\Delta$ on a finite domain,
\[
 \Delta\text{ not strongly rectangular}
 \quad\Longrightarrow\quad
 \sCSP(\Delta)\text{ is }\sharpP\text{-complete under }\leT.
\]
\end{theorem}

The implication supplies a hardness certificate: one pp-definable
relation with a failed rectangle is enough. The full finite-domain
tractability criterion in \cite{DR13} is stronger. Here temporal symmetry forces a particularly simple form even from
strong rectangularity alone.

An $s$-ary operation on $D$ is a function $p:D^s\to D$.
The operation $p$ preserves $R\subseteq D^k$ if, for all
$\bar a^1,\ldots,\bar a^s\in R$,
$p(\bar a^1,\ldots,\bar a^s)
 :=(p(a^1_i,\ldots,a^s_i))_{i=1}^k\in R$.
A \emph{polymorphism} of $\Gamma$ is an operation preserving every
$R\in\Gamma$; $\Pol(\Gamma)$ denotes the collection of these operations.
A \emph{Mal'tsev operation} is a ternary operation satisfying
\begin{equation}\label{eq:maltsev}
 m(x,y,y)=x,\qquad m(y,y,x)=x\qquad(x,y\in D).
\end{equation}

\begin{lemma}\label{lem:pp-preservation}
Every polymorphism of $\Gamma$ preserves every relation in $\ppcl\Gamma$.
If $\Pol(\Gamma)$ contains a Mal'tsev operation, then $\Gamma$ is
strongly rectangular.
\end{lemma}
\begin{proof}
For a pp definition, apply the operation coordinatewise both to the free
tuples and to chosen existential witnesses. Each atom remains true.
For the second assertion, apply $m$ to the three tuples in
\eqref{eq:rectangle} in the order
$m\bigl((\bar u,\bar v),(\bar u,\bar v'),(\bar u',\bar v')\bigr)=(\bar u',\bar v)$.
\end{proof}

\subsection{Temporal symmetry and finite witnesses}\label{sec:temporal-witnesses}

We use two consequences of homogeneity (\cref{lem:order-maps}).
An equivalence relation on $\Q$ invariant under $\Gord$ is equality
or universal, since all increasing pairs lie in one orbit. Also, for
finite $A\subseteq\Q$, any point outside $A$ can be moved by an
automorphism fixing $A$ pointwise. Indeed, we may move it within
the same gap of $A$.

\begin{lemma}\label{lem:collapse}
If a temporal relation $R$ lies outside $\EqConj$, some coordinate
projection of $R$, possibly $R$ itself, fails the parallelogram property.
In particular, any temporal language containing $R$ is not strongly
rectangular.
\end{lemma}
\begin{proof}
Among the coordinate projections of $R$ outside $\EqConj$, choose
one of minimum arity $r$, say $S$. It is nonempty, and $r\ge2$ since
unary temporal relations are empty or full. No two coordinates of $S$
are forced equal, since we could then delete one and recover $S$ by
adding that equality to a smaller projection in $\EqConj$. Thus every
nonempty proper set of coordinates has full projection. Indeed, its
projection belongs to $\EqConj$ by minimality and forces no equalities.

Suppose $S$ has the parallelogram property. Fix a coordinate $i$.
For each choice of the other coordinates, the set of possible values
at $i$ is a nonempty fiber. Two fibers that intersect must coincide
by \eqref{eq:rectangle}. The fibers cover $\Q$, so the distinct fibers
partition $\Q$. Since automorphisms in $\Gord$ permute these fibers,
the corresponding equivalence relation is invariant. A single class
would give $S=\Q^r$. Thus every fiber is a singleton, for every $i$.

Choose distinct $a_1,\ldots,a_{r-1}$ and let $b$ be their unique
completion in the last coordinate. Every automorphism fixing the
$a_i$ fixes $b$, so $b=a_j$ for some $j$. If $r=2$, this makes $S$
equality. Otherwise, move one $a_\ell$ with $\ell\ne j$ while fixing
all other $a_i$ and hence $b$. The resulting tuple and the original
tuple lie in $S$ and differ only at $\ell$, contradicting uniqueness
in that fiber. This proves the claim, since projections are pp-definable.
\end{proof}

\Needspace{12\baselineskip}
\begin{lemma}[Finite-chain bound]\label{lem:finite-witness}
Let $R\notin\EqConj$ be a $k$-ary temporal relation.
For every fixed $q\ge 3k-2$, the language $\{R_{[q]}\}$ is not
strongly rectangular and $\sCSP(\{R_{[q]}\})$ is $\sharpP$-complete.
\end{lemma}
\begin{proof}
By \cref{lem:collapse}, after reordering coordinates we may write a
projection with a failed rectangle as
\[
 S(\bar x,\bar y)\iff\exists\bar z\,R(\bar x,\bar y,\bar z),
 \qquad |\bar x|=p,\quad |\bar y|=s,\quad |\bar z|=t,
\]
where $p,s\ge1$ and $p+s+t=k$. Choose three tuples
\[
 (\bar u,\bar v,\bar w_1),\quad
 (\bar u,\bar v',\bar w_2),\quad
 (\bar u',\bar v',\bar w_3)\in R
 \qquad\text{with}\qquad (\bar u',\bar v)\notin S.
\]
The first two tuples share $\bar u$ and the last two share $\bar v'$.
Hence the set $D$ of values in the three tuples satisfies
\[
 |D|\le 2p+2s+3t=3k-(p+s)\le 3k-2.
\]
For any $q\ge3k-2$, choose an increasing injection $D\to[q]$.
It extends to an automorphism of $(\Q;<)$ by \cref{lem:order-maps}.
The images of the three tuples therefore lie in $R_{[q]}$.
The missing corner has no completion even over $\Q$, since applying
the inverse automorphism to such a completion would put $(\bar u',\bar v)$
in $S$. Thus the corresponding projection of $R_{[q]}$ still fails
the parallelogram property. Apply \cref{thm:finite-obstruction}.
\end{proof}

\noindent\emph{Acknowledgment.} We thank an anonymous reviewer for observing
that hardness holds on every fixed chain of size at least $3k$.
Counting the shared coordinates only once gives the bound $3k-2$.

\subsection{Counting dichotomy and algebraic characterization}\label{sec:temporal-dichotomy}

For the tractable counting formulas, we use the following partition numbers.
For $b,r\in\N_0$, the Stirling number $\stirling br$ counts the set partitions
of a $b$-element set into $r$ nonempty blocks, with $\stirling br=0$ for $r>b$.
It satisfies
\begin{equation}\label{eq:stirling-recurrence}
 \stirling00=1,\quad \stirling b0=0\ (b\ge1),\quad
 \stirling br=r\stirling{b-1}r+\stirling{b-1}{r-1}\ (1\le r\le b).
\end{equation}
The ordered Bell number $\mathrm F_b$ is
\begin{equation}\label{eq:bell}
 \mathrm F_b=\sum_{r=0}^b r!\stirling br.
\end{equation}

\begin{proposition}\label{prop:weak-main}
Let $\Gamma$ be a fixed finite temporal language.
The following structural conditions are equivalent:
\begin{equation}\label{eq:structural-equivalence}
 \Gamma\subseteq\EqConj
 \iff \Gamma\text{ is strongly rectangular}
 \iff \Pol(\Gamma)\text{ contains a Mal'tsev operation}.
\end{equation}
Furthermore, $W_\Gamma\in\FP$ if $\Gamma\subseteq\EqConj$;
$W_\Gamma$ is $\sharpP$-hard otherwise.
\end{proposition}
\begin{proof}
For the implication from the first condition to the third, assume
$\Gamma\subseteq\EqConj$ and define
\[
 m(x,y,z)=\begin{cases}z&x=y,\\x&x\ne y\end{cases}
\]
This operation preserves coordinate equalities and satisfies \eqref{eq:maltsev},
so it is a Mal'tsev polymorphism of $\Gamma$.
Together with \cref{lem:pp-preservation,lem:collapse}, this proves
\eqref{eq:structural-equivalence}.

Suppose $\Gamma\subseteq\EqConj$. Reject if an empty relation or
$\bot$ occurs. Expand the other constraints into coordinate equalities and
merge all forced-equality classes. If $b$ classes remain, then the values
$b_r(I)=r!\stirling br$, $W_\Gamma(I)=\mathrm F_b$,
$H_\Gamma(I)=n^b$, and $Z_\Gamma(I,q)=q^b$ can be computed in polynomial time.

Suppose $\Gamma\nsubseteq\EqConj$. \Cref{lem:collapse} implies that
$\Gamma$ is not strongly rectangular. Choose a $k$-ary
$R\in\Gamma\setminus\EqConj$ and set $q=3k-2$. This is a constant
depending only on the fixed language. By \cref{lem:finite-witness}
and \cref{prop:finite-equivalence},
\[
 \sCSP(\{R_{[q]}\})\leT\sCSP(\Gamma_q)\leT W_\Gamma,
\]
where the first problem is $\sharpP$-complete. This proves hardness.
\end{proof}

\begin{proof}[Proof of \cref{thm:temporal-main}]
Since $W_\Gamma,H_\Gamma,Z_\Gamma\in\sharpP$ by guessing a normalized rank
vector for $W_\Gamma$ or a binary-encoded assignment for $H_\Gamma,Z_\Gamma$
and checking all constraints, the theorem follows from
\cref{prop:finite-equivalence,prop:weak-main}.
\end{proof}

\section{The strict-permutation counting dichotomy}\label{sec:perm}

We prove \cref{thm:perm-main} by encoding linear extensions with
auxiliary variables and controlling their contribution to the count.

Betweenness illustrates the role of shared auxiliary variables.
Write $\Betw(a,b,c)$ for $(a<b<c)\vee(c<b<a)$.
For a poset represented by a directed acyclic graph $(X,E)$, introduce
labels $\ell,r$ and impose
\[
 \bigwedge_{v\in X}\Betw(\ell,v,r)
 \quad\wedge\quad
 \bigwedge_{(x,y)\in E}\Betw(\ell,x,y).
\]
With $\ell<r$, the first set of constraints places all original variables
between the two auxiliaries, and the second enforces $x<y$ on each edge.
Each linear extension gives one satisfying permutation in this orientation
and one in the reversed orientation, for a factor of $2$.
For an arbitrary $P$, the positive diagrams below supply a common
reference using only $P$-constraints, and the group classification
determines the corresponding counting factor.

\subsection{Pattern groups and linear extensions}\label{pre:patterns}

For $\sigma\in S_m$ and $J=\{j_1<\cdots<j_k\}\subseteq[m]$, the
pattern induced on $J$ is
$\pat_J(\sigma)=\std(\sigma(j_1),\ldots,\sigma(j_k))$.
A permutation class $\mathcal K$ is a collection of finite permutations
closed under taking patterns. Its level of size $m$ is
$\mathcal K_m=\mathcal K\cap S_m$. A \emph{group class} is a permutation
class for which every $\mathcal K_m$ is a subgroup of $S_m$.
For $F\subseteq S_m$, the generated subgroup $\langle F\rangle$
consists of all finite products of elements of $F$ and their inverses.
For $m\ge a+b$ and $a,b\in\N$, put
$B_m^{a,b}=\{\sigma\in S_m \mid \sigma([a])=[a],\allowbreak
\sigma(\{m-b+1,\ldots,m\})=\{m-b+1,\ldots,m\},\allowbreak
\sigma(i)=i\ (a<i\le m-b)\}$.
Let $\delta_m(i)=m+1-i$ be reversal,
$\zeta_m(i)=1+(i\bmod m)$ the cyclic shift,
$C_m=\langle\zeta_m\rangle$, and
$D_m=\langle\zeta_m,\delta_m\rangle$.

For $m\ge3$, $|C_m|=m$ and $|D_m|=2m$.
A \emph{directed circular order} is a list of distinct labels considered
up to cyclic rotation. An injective assignment to $(z_1,\ldots,z_m)$
has rank permutation in $C_m$ exactly when sorting the labels by increasing
assigned value gives a cyclic rotation of this list; $D_m$ also permits
rotations of its reverse.

Our $\std$, $B_m^{a,b}$, and $C_m$ are respectively
$\mathrm{red}$, $S_m^{a,b}$, and $Z_m$ in \cite{Leh20}.

\begin{theorem}\label{thm:group-class}
\cite{AB01}\cite[Theorem 3.1]{Leh20}
If $\mathcal K$ is a group class, then there exist $m_0\ge1$ and fixed
$a,b\in\N$ such that one fixed choice from the following list gives
$\mathcal K_m$ for every $m\ge m_0$:
\[
 B_m^{a,b},\qquad
 \langle B_m^{a,a},\delta_m\rangle,\qquad
 C_m,\qquad D_m,\qquad S_m.
\]
\end{theorem}

\label{pre:posets}
A strict partial order $\prec$ on a finite set $X$ is irreflexive and
transitive. A \emph{linear extension} is a bijection $\pi:X\to[|X|]$
such that $x\prec y\implies\pi(x)<\pi(y)$.
Let $e(X,\prec)$ be the number of linear extensions.
We represent $(X,\prec)$ by a directed acyclic graph $(X,E)$ whose
transitive closure is $\prec$. Then $\pi$ is a linear extension exactly
when $\pi(x)<\pi(y)$ for every $(x,y)\in E$.

\begin{theorem}\label{thm:linear-extensions}
\cite{BW91}
Computing $e(X,\prec)$ is $\sharpP$-complete under poly\-nomial-time
Turing reductions.
\end{theorem}

\subsection{Positive diagrams and auxiliary variables}\label{sec:perm-reduction}

Fix $P\subsetneq S_k$ with $P\ne\varnothing$; necessarily $k\ge2$.
For $m\ge k$, define a finite relation on $[m]$ by
\[
 R_m=\{(i_1,\ldots,i_k)\in[m]^k \mid 
        i_1,\ldots,i_k\text{ pairwise distinct},\
        \std(i_1,\ldots,i_k)\in P\}.
\]
Let $A_m=([m];R_m)$ and $G_m=\Aut(A_m)$.
For distinct variable labels $z_1,\ldots,z_m$, define the positive diagram
\begin{equation}\label{eq:positive-diagram}
 \mathcal D_m(z_1,\ldots,z_m)
 =\bigwedge_{(i_1,\ldots,i_k)\in R_m}P(z_{i_1},\ldots,z_{i_k}).
\end{equation}
\begin{lemma}\label{lem:positive}
For an injective assignment $f:\{z_1,\ldots,z_m\}\to\Q$, put
$\sigma=\std(f(z_1),\allowbreak\ldots,\allowbreak f(z_m))$. Then
$f\models\mathcal D_m(z_1,\ldots,z_m)$ if and only if $\sigma\in G_m$.
If $H=G_k$, then $H\ne S_k$ and
\begin{equation}\label{eq:group-pattern}
 G_m=\{\sigma\in S_m \mid (\forall J\in\tbinom{[m]}k)\ \pat_J(\sigma)\in H\}
 \qquad(m\ge k).
\end{equation}
Here $\binom{[m]}k$ denotes the family of $k$-element subsets of $[m]$.
\end{lemma}
\begin{proof}
By \eqref{eq:positive-diagram},
\[
 f\models\mathcal D_m(z_1,\ldots,z_m)
 \iff \sigma(R_m)\subseteq R_m
 \iff \sigma(R_m)=R_m
 \iff\sigma\in G_m.
\]
The middle equivalence follows from finite cardinality and bijectivity
of $\sigma$. If $H=S_k$, transitivity of $S_k$ on ordered injective
$k$-tuples forces $R_k$ to be empty or to contain every such tuple,
contrary to $\varnothing\subsetneq P\subsetneq S_k$.
To prove \eqref{eq:group-pattern}, fix $\sigma\in S_m$ and
$J=\{j_1<\cdots<j_k\}\subseteq[m]$, and write
$\sigma(J)=\{u_1<\cdots<u_k\}$. Put $\tau=\pat_J(\sigma)$, so
$\sigma(j_i)=u_{\tau(i)}$ for $i\in[k]$.
The increasing relabellings $j_i\mapsto i$ and $u_i\mapsto i$ turn
$R_m\cap J^k$ and $R_m\cap\sigma(J)^k$, respectively, into $R_k$,
since they preserve relative order. Thus $\sigma$ maps $R_m\cap J^k$
onto $R_m\cap\sigma(J)^k$ exactly when $\tau\in\Aut([k];R_k)=H$.
Every tuple of $R_m$ has $k$ distinct entries, so taking all $J$ proves
\eqref{eq:group-pattern}.
\end{proof}

Set $G_m=S_m$ for $m<k$. By \eqref{eq:group-pattern}, taking any
pattern of an element of $G_m$ produces an element of the corresponding
smaller group. Thus $\bigcup_{m\ge1}G_m$ is a group class.
For $m\ge k$, choose $\tau\in S_k\setminus G_k$.
The permutation $(\tau(1),\ldots,\tau(k),k+1,\ldots,m)$ has forbidden
pattern $\tau$, so $G_m\ne S_m$. This excludes the eventual $S_m$ case
in \cref{thm:group-class}.
Consequently, $G_m$ has one fixed eventual form among
\begin{equation}\label{eq:four-groups}
 B_m^{a,b},\quad\langle B_m^{a,a},\delta_m\rangle,
 \quad C_m,\quad D_m.
\end{equation}
The group form and a sufficiently large $m$ depend only on $P$.
In each case the construction has the same local pattern:
\[
 U(v):\quad\cdots,u_L,v,u_{L+1},\cdots,
 \qquad
 F(x,y):\quad\cdots,u_L,x,y,u_{L+1},\cdots.
\]
The first diagram places every original variable in a shared gap or arc;
the second enforces precedence within it. To keep both diagrams on $m$
labels, the second omits one auxiliary away from the two endpoints.
The proof below verifies that this omission preserves the common reference
and computes the number of extensions of each linear extension.

\begin{lemma}\label{lem:anchors}
For each eventual form in \eqref{eq:four-groups}, there is a constant $m$,
depending only on $P$, such that every $n$-element poset $(X,\prec)$,
$n\ge1$, can be transformed in polynomial time into an instance $I_X$
of $\sPerm(\{P\})$ on variables
$V_X=X\mathbin{\dot\cup}\{u_1,\ldots,u_{m-1}\}$ satisfying
\begin{equation}\label{eq:anchor-factor}
 \sPerm(\{P\})(I_X)=c_n\,e(X,\prec).
\end{equation}
All constraint scopes contain distinct labels, and $c_n>0$ is given by
\[
\begin{array}{c|cccc}
G_m&B_m^{a,b}&\langle B_m^{a,a},\delta_m\rangle&C_m&D_m\\\hline
c_n&a!b!&2(a!)^2&n+m-1&2(n+m-1).
\end{array}
\]
\end{lemma}
\begin{proof}
Choose $m$ sufficiently large that the fixed group form given by
\cref{thm:group-class} applies. Introduce auxiliary variables
$u_1,\ldots,u_{m-1}$, distinct from $X$, and put $N=n+m-1$.
For $B_m^{a,b}$, choose $a+2\le L\le m-b-3$ and $c=u_{a+1}$;
for $\langle B_m^{a,a},\delta_m\rangle$, use the same choices with $b=a$.
For $C_m,D_m$, choose $m\ge7$, $2\le L\le m-3$, and $c=u_1$.
Define $U(v)=\mathcal D_m(u_1,\ldots,u_L,v,u_{L+1},\ldots,u_{m-1})$
for $v\in X$.
Choose a directed acyclic graph $(X,E)$ whose transitive closure is $\prec$.
Write $c=u_j$ with $j<L$. For each $(x,y)\in E$, define
\[
 F(x,y)=\mathcal D_m(u_1,\ldots,\widehat{u_j},\ldots,u_L,x,y,
 u_{L+1},\ldots,u_{m-1}),
\]
where the hat denotes omission of $u_j$, with all other entries kept in order.
Since $c\notin\{u_L,u_{L+1}\}$, the list retains both $u_L$ and $u_{L+1}$.
The instance $I_X$ consists of the constraints in
\[
 \bigwedge_{v\in X}U(v)\ \wedge\ \bigwedge_{(x,y)\in E}F(x,y),
\]
after expanding every $\mathcal D_m$ by \eqref{eq:positive-diagram}.
The number of bijections $f:V_X\to[N]$ satisfying this conjunction is
$\sPerm(\{P\})(I_X)$; we prove that it equals $c_n e(X,\prec)$.

Suppose first $G_m=B_m^{a,b}$. By \cref{lem:positive}, each $U(v)$
permits arbitrary permutations of exactly the first $a$ and the last $b$
auxiliary variables, fixes the order of the remaining auxiliary variables,
and places $v$ between
$u_L$ and $u_{L+1}$. Since $n\ge1$, there are exactly $a!b!$ permitted
orders of the auxiliary variables, and all variables of $X$ lie in the same gap.
Fix one such arrangement and a bijection $f$ satisfying all $U(v)$.
Removing the interior auxiliary variable $c=u_{a+1}$ preserves both boundary blocks.
In the list defining $F(x,y)$, the labels $u_L,x,y,u_{L+1}$ occupy
positions $L-1,L,L+1,L+2$, all between $a+1$ and $m-b$ by the bounds on $L$.
Consequently, $f\models F(x,y)$ if and only if $f(x)<f(y)$.
Thus $f$ satisfies every edge diagram exactly when reading $X$ in
increasing order of its values gives a linear extension of $(X,\prec)$.
Conversely, inserting a linear extension into this gap determines a
unique satisfying bijection $V_X\to[N]$ for each of the $a!b!$ orders
of the auxiliary variables, giving
$\sPerm(\{P\})(I_X)=a!b!\,e(X,\prec)$.

If $G_m=\langle B_m^{a,a},\delta_m\rangle$, reversal exchanges the two
boundary blocks, so $\delta_m B_m^{a,a}\delta_m=B_m^{a,a}$ and
$G_m=B_m^{a,a}\cup\delta_m B_m^{a,a}$.
In every diagram, $u_L$ precedes $u_{L+1}$ among the middle positions.
Thus $f(u_L)<f(u_{L+1})$ forces every local rank permutation into $B_m^{a,a}$,
whereas $f(u_L)>f(u_{L+1})$ forces every one into $\delta_m B_m^{a,a}$.
The first class has $(a!)^2e(X,\prec)$ assignments by the preceding argument.
Define $f^{\mathrm{rev}}(v)=N+1-f(v)$ for $v\in V_X$.
In every diagram, the local rank permutation $\sigma$ becomes
$\delta_m\sigma\in G_m$, so all constraints remain satisfied and the two
classes are exchanged. Since $(f^{\mathrm{rev}})^{\mathrm{rev}}=f$, this map
is a bijection between the two classes, giving
$\sPerm(\{P\})(I_X)=2(a!)^2e(X,\prec)$.

If $G_m=C_m$, \cref{lem:positive} identifies each diagram with the
directed circular order of its listed labels. Thus all $U(v)$ hold
exactly when the auxiliary variables have circular order $(u_1,\ldots,u_{m-1})$
and every $v\in X$ lies in the directed arc from $u_L$ to $u_{L+1}$.
Removing $c$ preserves both endpoints and this arc, so $F(x,y)$ holds
exactly when $x$ precedes $y$ along the arc. All edge diagrams hold
exactly when reading $X$ along the arc gives a linear extension.
Conversely, inserting a linear extension between $u_L$ and $u_{L+1}$ gives a
unique satisfying circular order. Choosing any of the $N$ labels as the
first and assigning $1,\ldots,N$ along the resulting list determines
$N$ distinct satisfying bijections per circular order, giving
$\sPerm(\{P\})(I_X)=N\,e(X,\prec)$.

If $G_m=D_m$, each diagram permits its listed circular order and its
reverse. Every $U(v)$ contains all auxiliary variables, and every $F(x,y)$ contains
$m-2\ge3$ of them. Since three distinct auxiliary variables distinguish a circular
order from its reverse, the orientation choices in all diagrams agree.
The orientation $(u_1,\ldots,u_{m-1})$ contributes $N\,e(X,\prec)$
assignments by the cyclic argument. The map $f\mapsto f^{\mathrm{rev}}$
bijects this class with the disjoint class of the reverse orientation, giving
$\sPerm(\{P\})(I_X)=2N\,e(X,\prec)$.
This proves \eqref{eq:anchor-factor}.

The instance has $n+m-1$ variables and $n+|E|$ diagrams, each containing
at most $m^k$ constraints. Since $k,m$ depend only on $P$, the
construction is polynomial-time.
\end{proof}

\begin{proof}[Proof of \cref{thm:perm-main}]
For an instance $I=(V,\mathcal C)$, guessing a uniquely encoded bijection
$V\to[|V|]$ and checking all constraints gives $\sPerm(\Lambda)\in\sharpP$.
If every predicate in $\Lambda$ is empty or full, return $0$ when an empty
predicate occurs in $\mathcal C$, and $|V|!$ otherwise.

Otherwise choose a nonempty proper $P\in\Lambda$. For an $n$-element poset
$(X,\prec)$ with $n\ge1$, \cref{lem:anchors} gives
$e(X,\prec)=\sPerm(\{P\})(I_X)/c_n$.
Since $P\in\Lambda$ and $c_n>0$ has polynomial bit length, one
$\sPerm(\Lambda)$ query and exact division recover $e(X,\prec)$.
For $n=0$, the answer is $1$. Thus \cref{thm:linear-extensions} gives
$\sharpP$-hardness.
\end{proof}

\Needspace{11\baselineskip}
\section*{AI methodology statement}
We used OpenAI's GPT-5.6~Sol to review the literature, explore proof strategies,
and draft the paper. In particular, it helped us show that every temporal
relation outside the tractable class has a coordinate projection that violates
the parallelogram property (Lemma~\ref{lem:collapse}). It also helped us use
a constant number of auxiliary variables to reduce counting linear extensions
to counting satisfying permutations (Lemma~\ref{lem:anchors}). With assistance from OpenAI's
GPT-6~Astra, we reorganized the proofs and revised the prose.
We independently formulated the research questions and developed the unified
framework. We checked and finalized all claims and proofs and take full
responsibility for the paper.
The~\href{https://github.com/liuchliuch/temporal-counting-lean}{\leanIcon\,Lean~formalization}
is available on GitHub.

\label{end:main}

\clearpage
\appendix
\section{Counting orbits under the relational structure}\label{sec:orbits}

Fix a finite temporal language $\Gamma$ and an instance
$I=(V,\mathcal C)$ with $n=|V|$. Let
$\A_\Gamma=(\Q;(R)_{R\in\Gamma})$ and
$G_\Gamma=\Aut(\A_\Gamma)$. Define the intrinsic-orbit count by
\[
 O_\Gamma(I)=|\Sol_\Gamma(I)/G_\Gamma|.
\]
Since $\Gord\le G_\Gamma$, we have
$O_\Gamma(I)\le W_\Gamma(I)<\infty$ and
$O_\Gamma(I)>0\iff W_\Gamma(I)>0\iff\Sol_\Gamma(I)\ne\varnothing$.
For $n=0$, the empty assignment contributes $1$ unless $\bot$ occurs.
\Cref{tab:models} compares the four counting conventions.

\begin{table}[ht]
\centering
\begin{tabularx}{\linewidth}{@{}lXl@{}}
\toprule
Count & Counted assignments or equivalence classes & Available values\\
\midrule
$W_\Gamma(I)$ & Same class iff all pairwise comparisons $<,=,>$ agree
& $\Q$\\
$O_\Gamma(I)$ & Same class iff $g=\alpha\circ f$ for some
$\alpha\in G_\Gamma$, where $f,g:V\to\Q$
& $\Q$\\
$H_\Gamma(I)$ & Individual satisfying maps & $[n]$\\
$Z_\Gamma(I,q)$ & Individual satisfying maps; $q$ is a binary input
& $[q]$\\
\bottomrule
\end{tabularx}
\caption{Four counts of satisfying assignments, extending \cref{def:counts}.}
\label{tab:models}
\end{table}

\begin{samepage}
\begin{theorem}\label{thm:orbit-extension}
For every fixed finite temporal language $\Gamma$,
\[
 O_\Gamma\eqT W_\Gamma\eqT H_\Gamma\eqT Z_\Gamma,
 \qquad O_\Gamma\in\sharpP.
\]
Moreover,
\[
 \begin{cases}
 O_\Gamma\in\FP,&\Gamma\subseteq\EqConj;\\
 O_\Gamma\text{ is }\sharpP\text{-complete},&\Gamma\nsubseteq\EqConj.
 \end{cases}
\]
\end{theorem}
\end{samepage}

To prove \cref{thm:orbit-extension}, \cref{pre:five-groups} classifies
$G_\Gamma$ and uses its orbit factors to obtain $O_\Gamma\leT W_\Gamma$.
\Cref{sec:orbit-reductions} proves the reverse reduction for all five
groups. \Cref{sec:orbit-dichotomy} establishes membership in
$\sharpP$ and transfers the dichotomy from \cref{thm:temporal-main}.

\subsection{The five temporal automorphism groups}\label{pre:five-groups}

Define the temporal relations
\begin{align*}
 \Betw(x,y,z)&\iff(x<y<z)\vee(z<y<x),\\
 \Cycl(x,y,z)&\iff(x<y<z)\vee(y<z<x)\vee(z<x<y).
\end{align*}
The relation $\Sep(x,y,u,v)$ holds exactly when all four arguments
are distinct and exactly one of $u,v$ lies strictly between $x,y$.
Let $\Gbet=\Aut(\Q;\Betw)$, $\Gcyc=\Aut(\Q;\Cycl)$,
$\Gsep=\Aut(\Q;\Sep)$, and $\Gsym=\Sym(\Q)$.
An unoriented circular order identifies a directed circular order with
its reversal.

\begin{theorem}\label{thm:cameron}
\cite{Cam76}\cite[Theorem 4]{BK10}
For every temporal language $\Gamma$,
\[
 G_\Gamma\in\{\Gord,\Gbet,\Gcyc,\Gsep,\Gsym\}.
\]
The orbits of assignments with $r\ge1$ used values are respectively
ordered partitions, ordered partitions modulo reversal, circularly
ordered partitions, circularly ordered partitions modulo reversal,
and unordered set partitions.
\end{theorem}

We prove the orbit descriptions in \cref{thm:cameron} in two steps.
First, an automorphism preserves equality blocks; we determine their
possible orders. Preserving $<$ fixes the order. For $\Betw$, the images
of the two extremes force the map to be increasing or decreasing.
The relation $\Cycl$ fixes the circular order. For $\Sep$, cutting at
one selected point reduces separation to betweenness on the remaining
points, fixing their circular order up to reversal. For at most three
points, every permutation is a rotation or a reversed rotation.
The group $\Gsym$ allows any block order.

Second, we realize every permitted order. For $f,g:V\to\Q$ with the
same equality blocks, define $\alpha:f(V)\to g(V)$ by
$\alpha(f(v))=g(v)$. It suffices to extend $\alpha$ to an element of
$G_\Gamma$. Increasing maps extend by \cref{lem:order-maps}, and
reversal gives decreasing maps. For circular maps, pair the open arcs
between corresponding used values; the last arc joins the upper and
lower unbounded intervals in that order. Each arc is countable, dense,
and without endpoints. Enumerate each pair and alternately match the
next unused point on either side, preserving order; density and the
absence of endpoints permit each step. The union is a bijection, and
combining the arc maps with $\alpha$ gives an element of $\Gcyc$.
Reversal gives the other separation orientation. For $\Gsym$, biject
the two countably infinite complements.

\begin{lemma}\label{lem:orbit-factors}
For $r\ge1$, every $G_\Gamma$-orbit with $r$ used values contains exactly
$h_r(G_\Gamma)$ $\Gord$-orbits, where
\[
\begin{array}{c|ccccc}
 G&\Gord&\Gbet&\Gcyc&\Gsep&\Gsym\\\hline
 h_r(G)&1&\begin{cases}1&r=1\\2&r\ge2\end{cases}
 &r&\begin{cases}1&r=1\\2&r=2\\2r&r\ge3\end{cases}&r!
\end{array}
\]
Consequently, for $n\ge1$,
\begin{equation}\label{eq:orbit-factor}
 O_\Gamma(I)=\sum_{r=1}^n\frac{b_r(I)}{h_r(G_\Gamma)}.
\end{equation}
\end{lemma}
\begin{proof}
The blocks are distinct nonempty sets of variable labels.
For $r\ge2$, a linear block order and its reversal are distinct.
Its $r$ rotations are distinct, and for $r\ge3$ their reversals give
another $r$ orders. For $r=1,2$, count the distinct orders directly.
All $r!$ block orders represent the same unordered partition.
Since every $G_\Gamma$-orbit is either entirely satisfying or entirely
nonsatisfying, these factors give \eqref{eq:orbit-factor}.
\end{proof}

Since $G_\Gamma$ depends only on the fixed language,
\cref{lem:orbit-factors,prop:block-recovery} give
\begin{equation}\label{eq:O-to-W}
 O_\Gamma\leT W_\Gamma.
\end{equation}

\subsection{Recovering weak-order counts}\label{sec:orbit-reductions}

We prove $W_\Gamma\leT O_\Gamma$ for all five groups in
\cref{thm:cameron}, assuming $n\ge1$.

\begin{lemma}\label{lem:order-reversal}
If $G_\Gamma=\Gord$, then $W_\Gamma=O_\Gamma$.
If $G_\Gamma=\Gbet$, then
$W_\Gamma(I)=2O_\Gamma(I)-b_1(I)$, where $b_1(I)\in\{0,1\}$
is computable by checking the all-equal assignment.
\end{lemma}
\begin{proof}
Substitute the first two columns of \cref{lem:orbit-factors} into
\eqref{eq:orbit-factor}.
\end{proof}

\begin{lemma}\label{lem:cyclic-orbits}
If $G_\Gamma=\Gcyc$, then $O_\Gamma(I^{+1})=2W_\Gamma(I)$.
\end{lemma}
\begin{proof}
Put $a_r=b_r(I)/r$, the number of satisfying directed circular orders
of $r$ blocks. A new labelled variable joins one of the $r$ blocks or
creates a block in one of the $r$ circular gaps, giving $2r$ extensions
also for $r=1,2$. Deleting the new variable recovers the old circular
order uniquely. Thus
$O_\Gamma(I^{+1})=\sum_{r=1}^n2r a_r=2\sum_{r=1}^n b_r(I)=2W_\Gamma(I)$.
\end{proof}

\begin{lemma}\label{lem:symmetric-orbits}
If $G_\Gamma=\Gsym$, then $W_\Gamma\leT O_\Gamma$.
\end{lemma}
\begin{proof}
Set $a_r=b_r(I)/r!$. Let $U_t(r)$ count the partitions obtained from a
fixed satisfying $r$-block partition by adding $t$ labelled variables,
each joining an existing block or forming a new block.
The first new variable has $r$ choices of old block and one way to form
a new block, so $U_0(r)=1$ and $U_{t+1}(r)=rU_t(r)+U_t(r+1)$.
Induction gives $\degp U_t=t$ and $[r^t]U_t=1$. Hence the $n$ queries
\[
 O_\Gamma(I^{+t})=\sum_{r=1}^n U_t(r)a_r,
 \qquad 0\le t<n,
\]
recover all $a_r$ by \cref{lem:interpolation}, and then
$W_\Gamma(I)=\sum_{r=1}^n r!a_r$.
The coefficients count partitions of at most $2n$ variables and have
polynomial bit length.
\end{proof}

For the remaining group $G_\Gamma=\Gsep$, we use generating functions
to show that padded orbit counts determine the block counts.

A formal power series over $\Q$ is an expression
$F(z)=\sum_{t\ge0}c_tz^t\in\Q[[z]]$ with $c_t\in\Q$.
Write $[z^t]F=c_t$. An exponential generating function has the form
$\sum_{t\ge0}a_tz^t/t!$; in particular, $e^z=\sum_{t\ge0}z^t/t!$.
Formal differentiation is defined by
$F'(z)=\sum_{t\ge1}t c_tz^{t-1}$.
For $s\in\N_0$, the notation $F(z)=O(z^s)$ means
$[z^t]F=0$ for $0\le t<s$.
Products, reciprocals with nonzero constant term, and compositions with
zero-constant-term inner series are computed coefficientwise to any fixed
degree. If $u(z)\in\Q[[z]]$ satisfies $u(0)=1$ and $u'(0)\ne0$, then
for every polynomial $Q(Y)$,
\begin{equation}\label{eq:order-of-vanishing}
 Q(u(z))=O(z^s)
 \iff (Y-1)^s\text{ divides }Q(Y).
\end{equation}
For nonzero $Q$, factor $Q(Y)=(Y-1)^e T(Y)$ with $T(1)\ne0$ and
substitute $u(z)-1=u'(0)z+O(z^2)$ to obtain \eqref{eq:order-of-vanishing}.
For $t_1+\cdots+t_s=t$ with $s\ge1$ and $t_i\in\N_0$, the multinomial
coefficient $\binom{t}{t_1,\ldots,t_s}=t!/(t_1!\cdots t_s!)$
counts distributions of $t$ distinct labels into $s$ specified sets
of those sizes.

An involution on a set $X$ is a map $\iota:X\to X$ with
$\iota^2=\mathrm{id}_X$. If $X$ is finite, then
\begin{equation}\label{eq:burnside}
 |X/\{\mathrm{id}_X,\iota\}|
 =\frac{|X|+|\{x\in X \mid \iota(x)=x\}|}{2},
\end{equation}
because each nonfixed orbit has two elements and each fixed orbit has one.

\begin{lemma}\label{lem:circular-series}
Let $P_t(r)$ count the directed circular orders obtained from a fixed
circular order of $r\ge1$ blocks by adding $t\ge0$ labelled variables,
each joining an existing block or forming a new block in a circular gap.
Then
\begin{align}
 P_0(r)&=1,\qquad P_{t+1}(r)=rP_t(r)+rP_t(r+1),\label{eq:Prec}\\
 \sum_{t\ge0}P_t(r)\frac{z^t}{t!}
 &=\left(\frac{e^z}{2-e^z}\right)^r.\label{eq:circle-egf}
\end{align}
\end{lemma}
\begin{proof}
Joining an old block or creating a block in a circular gap gives
\eqref{eq:Prec}. For \eqref{eq:circle-egf}, new labels assigned to each
old block form an arbitrary set, with series $e^z$.
In each gap they form a sequence of nonempty blocks, with series
$\sum_{j\ge0}(e^z-1)^j=1/(2-e^z)$.
Multiplying these series for the $r$ old blocks and $r$ gaps distributes
the labels by the multinomial rule, giving \eqref{eq:circle-egf}.
\end{proof}

\begin{lemma}\label{lem:separation-orbits}
If $G_\Gamma=\Gsep$, then $W_\Gamma\leT O_\Gamma$ using $n+3$
queries on instances with at most $2n+2$ variables.
\end{lemma}
\begin{proof}
Set $a_r=b_r(I)/r$ for $1\le r\le n$, with $a_2=0$ if $n=1$,
and define $A(Y)=\sum_{r=1}^n a_rY^r$ and $s=a_1+a_2$.
Since $\Gcyc\le\Gsep=G_\Gamma$, each $a_r$ counts satisfying directed
circular orders of $r$ blocks. Reversal fixes such an order exactly
when it has at most two blocks.
An old one-block order has $1+(2^t-1)=2^t$ extensions fixed by reversal:
either all new labels join the old block, or a nonempty subset forms
the second block. For an old two-block order, each new variable joins
one of the two old blocks, again giving $2^t$ possibilities.
An old order with at least three blocks has no reversal-fixed extension.
Thus, after adding $t$ variables, exactly $2^t(a_1+a_2)=2^t s$
satisfying directed circular orders are fixed by reversal.
By \eqref{eq:burnside} and \cref{lem:circular-series},
\begin{equation}\label{eq:dihedral-values}
 2O_\Gamma(I^{+t})=\sum_{r=1}^n a_rP_t(r)+2^t s.
\end{equation}
Put $y(z)=e^z/(2-e^z)$, so $y(0)=1$ and $y'(0)=2$.
Since $e^{2z}=4y(z)^2/(1+y(z))^2$, the exponential generating
function of \eqref{eq:dihedral-values} is
\begin{equation}\label{eq:dihedral-egf}
 \sum_{t\ge0}2O_\Gamma(I^{+t})\frac{z^t}{t!}
 =A(y(z))+\frac{4s\,y(z)^2}{(1+y(z))^2}.
\end{equation}

Query $t=0,\ldots,n+2$ and solve \eqref{eq:dihedral-values} for
$a_1,\ldots,a_n,s$, treating $s$ as an extra unknown.
The actual block counts and $s=a_1+a_2$ provide a solution.
For uniqueness, let $\Delta a_1,\ldots,\Delta a_n,\Delta s$ be the
difference of two solutions and put $\Delta A(Y)=\sum_{r=1}^n\Delta a_rY^r$.
By \eqref{eq:dihedral-egf}, the homogeneous equations give
$\Delta A(y(z))+4\Delta s\,y(z)^2/(1+y(z))^2=O(z^{n+3})$.
Multiplying by $(1+y(z))^2$, whose constant coefficient is $4$,
preserves this vanishing order. Thus
\[
 Q(Y)=(1+Y)^2\Delta A(Y)+4\Delta s\,Y^2,
 \qquad Q(y(z))=O(z^{n+3}).
\]
By \eqref{eq:order-of-vanishing}, $(Y-1)^{n+3}\mid Q(Y)$.
A nonzero $Q$ has degree at most $n+2$, so $Q=0$.
Evaluating at $Y=-1$ gives $4\Delta s=0$; then
$(1+Y)^2\Delta A(Y)=0$, whence $\Delta A=0$.
Hence the linear system has full column rank.
The recurrence in \cref{lem:circular-series} computes its coefficients.
For $r\le n$ and $t\le n+2$, both $P_t(r)$ and the oracle answers
are at most $(2n+2)^{2n+2}$, while $2^t$ has $O(n)$ bits.
Thus exact elimination takes polynomial time by \cref{lem:interpolation},
and $W_\Gamma(I)=\sum_{r=1}^n r a_r$.
\end{proof}

\subsection{Equivalence and the dichotomy}\label{sec:orbit-dichotomy}

\begin{proposition}\label{prop:orbit-equivalence}
For every fixed finite temporal language,
\[
 O_\Gamma\eqT W_\Gamma,
 \qquad O_\Gamma\in\sharpP.
\]
\end{proposition}
\begin{proof}
The equivalence follows from \eqref{eq:O-to-W} and
\cref{thm:cameron,lem:order-reversal,lem:cyclic-orbits,lem:symmetric-orbits,lem:separation-orbits}.
For membership with $n\ge1$, order $V$ as $v_1,\ldots,v_n$ and guess
an assignment $f:V\to[n]$ represented by a normalized rank vector.
Accept it exactly when it satisfies $I$ and passes the following
canonicality test for its $G_\Gamma$-orbit:
\[
\begin{array}{c|l}
G_\Gamma&\text{canonicality test}\\\hline
\Gord&\text{every normalized rank vector is canonical};\\
\Gbet&\text{lexicographically least of the vector and its block reversal};\\
\Gcyc&\text{lexicographically least among its block rotations};\\
\Gsep&\text{lexicographically least among its rotations and reversals};\\
\Gsym&\text{blocks ordered by their least variable label}.
\end{array}
\]
The first four tests inspect at most $2n$ vectors; the last sorts at most
$n$ blocks. Each satisfying orbit has exactly one accepted rank vector.
\end{proof}

\begin{proof}[Proof of \cref{thm:orbit-extension}]
\Cref{prop:orbit-equivalence,thm:temporal-main} give the counting
equivalences, membership in $\sharpP$, and the hard branch.
If $\Gamma\subseteq\EqConj$, reject an empty relation or $\bot$ and
merge all forced-equality classes. If $b$ classes remain, then
$G_\Gamma=\Sym(\Q)$, so its orbits are exactly the set partitions of
these classes. Hence $O_\Gamma(I)=\mathrm B_b=\sum_{r=0}^b\stirling br$,
the Bell number, computable in polynomial time by
\eqref{eq:stirling-recurrence}.
\end{proof}

\section{Injectivity, model boundaries, and decision problems}\label{sec:comparison}

Fix a finite temporal language $\Gamma$ and an instance
$I=(V,\mathcal C)$ with $n=|V|$.
We count bijections $\pi:V\to[n]$ satisfying temporal constraints,
whose scopes may repeat a variable. Define
\begin{equation*}
 J_\Gamma(I)=|\{\pi\colon V\to[n] \mid \pi\text{ bijective},\ \pi\models I\}|
            =b_{\Gamma,n}(I).
\end{equation*}
The last equality holds because an $n$-block weak order on $V$ has
only singleton blocks.

Let $\EqBool$ consist of temporal relations whose membership depends only
on which coordinates are equal, equivalently, relations definable by
Boolean combinations of equalities $x_i=x_j$.
With $\EqConj$ from \cref{sec:classifications}, we have
$\EqConj\subsetneq\EqBool$, $(=)\in\EqConj$, and
$(\ne)\in\EqBool\setminus\EqConj$.
To prove \cref{thm:inj-main}, \cref{prop:minor-translation} converts
repeated-variable scopes into permutation predicates while preserving
the satisfying permutations, allowing \cref{thm:perm-main} to apply.

\begin{theorem}\label{thm:inj-main}
For a fixed finite temporal language $\Gamma$, with repeated variables
allowed in constraint scopes,
\[
 \begin{cases}
 J_\Gamma\in\FP,&\Gamma\subseteq\EqBool;\\
 J_\Gamma\text{ is }\sharpP\text{-complete},&\Gamma\nsubseteq\EqBool.
 \end{cases}
\]
In the first branch every input has answer $0$ or $n!$.
Moreover $J_\Gamma\leT W_\Gamma$.
\end{theorem}

\begin{example}\label{ex:repeated}
Let $R(x,y,z)\iff(x,y,z\text{ pairwise distinct})\vee(x=y<z)$.
The all-distinct restriction of $R$ is full, but
$R(u,u,v)\iff u<v$ under an injective assignment to distinct labels
$u,v$. Thus $J_{\{R\}}$ is $\sharpP$-complete.
\end{example}

\begin{proposition}\label{prop:minor-translation}
For each $R\in\Gamma$ of arity $k$ and each surjection
$\lambda:[k]\twoheadrightarrow[\ell]$, where $1\le\ell\le k$, put
\[
 P_{R,\lambda}
 =\{\sigma\in S_\ell \mid
     R(\sigma(\lambda(1)),\ldots,\sigma(\lambda(k)))\}.
\]
The map $\lambda$ records which argument positions use the same variable.
Let $\Lambda_\Gamma$ be the finite language of all these predicates.
After checking logical equalities and $\bot$, non-rejected instances of
$J_\Gamma$ and $\sPerm(\Lambda_\Gamma)$ admit polynomial-time translations
in both directions, preserving the variable set and satisfying permutations.
Moreover,
\begin{equation}\label{eq:equality-minor-condition}
 \Gamma\subseteq\EqBool
 \iff(\forall P_{R,\lambda}\in\Lambda_\Gamma)\
 P_{R,\lambda}\in\{\varnothing,S_\ell\}.
\end{equation}
\end{proposition}
\begin{proof}
A logical equality between distinct labels, or an occurrence of $\bot$,
gives count $0$; equalities of a label with itself may be deleted.
For a constraint $R(v_1,\ldots,v_k)$, list its distinct variable labels as
$u_1,\ldots,u_\ell$ and define $\lambda(i)=j$ when $v_i=u_j$.
For every bijection $\pi:V\to[n]$, order-type invariance
(\cref{lem:types}) gives
\[
 R(\pi(v_1),\ldots,\pi(v_k))
 \iff
 \std(\pi(u_1),\ldots,\pi(u_\ell))\in P_{R,\lambda}.
\]
The constraint becomes $P_{R,\lambda}(u_1,\ldots,u_\ell)$ in the
forward translation. In the reverse translation, replace
$P_{R,\lambda}(u_1,\ldots,u_\ell)$ by $R(u_{\lambda(1)},\ldots,u_{\lambda(k)})$.
These replacements preserve the variable set and satisfying permutations
and take polynomial time because $\Gamma$ is fixed.

For \eqref{eq:equality-minor-condition}, every equality pattern on $[k]$
is represented by a surjection $\lambda$: positions $i,j$ are equal
exactly when $\lambda(i)=\lambda(j)$.
With this pattern fixed, the orders of the $\ell$ distinct values range
over $S_\ell$. Thus $P_{R,\lambda}$ is empty or full exactly when
membership in $R$ is constant on this equality pattern. Applying this
to every $R$ and $\lambda$ proves \eqref{eq:equality-minor-condition}.
\end{proof}

\begin{proof}[Proof of \cref{thm:inj-main}]
The translations and criterion \eqref{eq:equality-minor-condition} in
\cref{prop:minor-translation}, together with \cref{thm:perm-main}, give
the dichotomy, including membership in $\sharpP$ and the counts $0,n!$
in the tractable case.
For $n\ge1$, \cref{prop:block-recovery} computes
$J_\Gamma(I)=b_{\Gamma,n}(I)$ from a $W_\Gamma$ oracle.
For $n=0$, check the empty assignment directly.
\end{proof}

\begin{corollary}\label{cor:injective-orbits}
For $n\ge1$, define
$J^{\mathrm{orb}}_\Gamma(I)=|\{f\in\Sol_\Gamma(I) \mid f\text{ injective}\}/G_\Gamma|$.
Then
\[
 J^{\mathrm{orb}}_\Gamma(I)=\frac{J_\Gamma(I)}{h_n(G_\Gamma)},
 \qquad J^{\mathrm{orb}}_\Gamma\eqT J_\Gamma.
\]
\end{corollary}
\begin{proof}
Every injective assignment has $n$ used values, so \cref{lem:orbit-factors}
gives the common factor $h_n(G_\Gamma)$. For fixed $\Gamma$, this factor
is positive and computable in polynomial time, with polynomial bit length.
Exact division and multiplication give the two reductions.
\end{proof}

\begin{example}\label{ex:counts}
The three-variable instance in \cref{intro:models} has
$J(I)=3$, $W(I)=5$, and $H(I)=9$.
For two distinct labels with the constraint $x=y$, we have
$W(I)=1$ but $J(I)=0$.
For an equality-only language and two unrestricted labels,
$W(I)=3$ and $O(I)=2$.
\end{example}

For a permutation predicate $P\subseteq S_k$, define its strict temporal
realization by
\[
 R_P=\{\bar a\in\Q^k \mid a_1,\ldots,a_k\text{ pairwise distinct},
                              \ \std(\bar a)\in P\}.
\]
In an instance using these relations on distinct-variable scopes,
refine a satisfying weak order by ordering the variables within each
block. No two variables in one constraint are tied, so this preserves
all constraint orders. Thus a satisfying weak order exists exactly when
a satisfying permutation exists, although refinement does not preserve
counts. Binary disequality, discussed after \cref{intro:permutation},
exhibits the resulting difference in counting complexity.

\Cref{prop:finite-equivalence} treats $q$ as part of the input.
For fixed $q=2$, the relation $<$ consists only of $(1,2)$.
Merge logical equalities and let each constraint $x<y$ force $x=1,y=2$.
Reject conflicting forced values; each unrestricted equality class then
contributes a factor of $2$.
Hence $\sCSP((<)_{[2]})\in\FP$, although
$W_{\{<\}}$ is $\sharpP$-complete.

\end{document}